\documentclass[final,3p,times]{elsarticle}

\usepackage{amssymb}

\usepackage{amsmath}
\usepackage{float}
\usepackage{setspace}
\usepackage{color}

\journal{Journal of Subatomic Particles and Cosmology}

\begin{document}

\begin{frontmatter}

\title{Dynamical response of kaon-condensed matter to neutron-star oscillations}

\author[TM]{Takumi Muto} 
\ead{takumi.muto@chibatech.ac.jp}
\author[HS]{Hajime Sotani} 
\ead{sotani@yukawa.kyoto-u.ac.jp} 
\author[TT]{Toshitaka Tatsumi}  
\ead{tatsumitoshitaka@gmail.com}

\affiliation[TM]{organization={Department of Physics, Chiba Institute of Technology},
Department and Organization
addressline={2-1-1 Shibazono},
city={Narashino},
state={Chiba},
postcode={275-0023},
country={Japan}   
}
\affiliation[HS]{organization={Dept. of Mathematics and Physics, Kochi Univ.},
Department and Organization
           addressline={2-5-1 Akebono-Cho},
           city={Kochi},
           postcode={780-8520},
           country={Japan}   }
\affiliation[TT]{organization={Home},
Department and Organization
           addressline={52-4 Kitashirakawa Kamiikeda-Cho},
           city={Kyoto},
           postcode={606-8287},
           country={Japan} 
}

\begin{abstract}
Dynamical response of kaon-condensed phase to neutron-star oscillations is investigated.
The adiabatic sound velocity with  frozen weak reactions, generated 
by oscillations of neutron stars, is obtained in the low-temperature case.
Combined with the standard sound velocity, which has 
kink structures at the onset of additional particles such as hyperons and kaon condensation, 
it is shown that a signature unique to kaon condensation appears in the g-mode oscillation frequency. In high temperature case, the shifts in particle number densities due to the volume change and those due to deviations from  chemical equilibrium associated with weak reactions are correlated with  each other, leading to damping of oscillations and dissipation of the vibrational energy. 
\end{abstract}


\end{frontmatter}

\section{Introduction}
\label{sec1}

As one of the novel hadronic phases which may be realized in the core of neutron stars, kaon condensation (KC) has been investigated in the interdisciplinary fields of nuclear and subnuclear physics, astrophysics, and condensed matter physics from theoretical and observational viewpoints. 
The kaon-condensed phase is characterized by the Bose-Einstein condensation of strangeness degrees of freedom~\cite{mtt1993,g2000,tolos2020}, and it may be realized as a consequence of spontaneous breakdown of SU(3) $_{\rm L}$ $\times$ SU(3)$_{\rm R}$ chiral symmetry. 
In a series of our recent works, a possible coexistent phase of KC and hyperons ($Y$) [abbreviated as ($Y$+$K$) phase] has been considered as a realistic form of dense hadronic matter with multi-strangeness~\cite{mmt2021,m2025}, although the existence of the ($Y$+$K$) phase has not yet been established.

The ($Y$+$K$) phase has the unique features common to both KC and hyperon-mixing; It brings about significant softening of the equation of state (EOS) at high densities~\cite{lattimer2021}. It also leads to non-standard cooling of neutron stars through rapid neutrino-emitting weak processes~\cite{marino2024}. 
Concerning the former property, we have obtained the EOS with the ($Y$+$K$) phase, which is consistent with the observations of masses and radii for massive neutron stars by introducing the universal three-baryon repulsion~\cite{tnt2008}.

 Future astrophysical phenomena, such as binary neutron-star mergers, core-collapse supernovae, mini-collapse due to phase transition of matter in neutron stars, may further provide us with information on dynamical properties of dense hadronic matter. 
In this paper, we investigate a dynamical response of kaon condensation to neutron-star oscillations based on the EOS with the ($Y$+$K$) phase and search for unique signals indicating the coexistence of hyperons and KC.
 
\section{Linear responce of kaon-condensed matter to oscillation of neutron stars}
\label{sec:responce}

The ($Y$+$K$) phase consists of KC, baryons $b$ ($b = p, n, \Lambda, \Sigma^-, \Xi^-$) and leptons $l$ ($l = e^-, \mu^-$). 
The uniform matter with volume $V$ is considered, and matter composition of the ground state is specified by the number density $\rho_i$ ($i$=KC, baryons $b$, leptons $l$) obeying charge neutrality, baryon number conservation, and $\beta$-equilibrium. 
In addition to $\Lambda$, only the negatively charged hyperons, $\Sigma^-$ and $\Xi^-$, are taken into account as candidates of hyperons, since they are assisted to appear by the negatively charged leptons.
The nonlinear representation of the $s$-wave classical kaon field is given as
$ K^-=(f \theta/\sqrt{2} )\exp{(-i\mu_K t)}$, 
where $\theta$ is the chiral angle, $\mu_K$ the kaon chemical potential, and $f$ is the meson decay constant, for which we  simply adopt the pion decay constant $\sim 93$~MeV in the lowest-order chiral perturbation theory. 

The effective chiral Lagrangian (ChL)  for kaon ($K$) - baryon ($B$) and $K$-$K$ interactions is utilized within chiral symmetry approach in combination with the interaction model between baryons. In the ChL, one can read the $s$-wave $K$-$B$ scalar and vector interactions; The former is 
 the ``$Kn$ sigma term'' ($\Sigma_{Kn}$), which simulates explicit breaking of chiral symmetry and works as a driving force of KC. Throughout the paper, we take $\Sigma_{Kn}$=300~MeV and 400~MeV. The latter is the Tomozawa-Weinberg term, which is an attractive force for nucleons, while being repulsive for $\Sigma^-$ and $\Xi^-$ hyperons. 
For the baryon-baryon interactions, the meson-exchange picture between baryons within the relativistic mean-field (RMF) theory is adopted without including the nonlinear self-interacting meson field terms. In addition, the universal three-baryon repulsion  and the phenomenological three-nucleon attraction are introduced as density-dependent effective two-body potentials~\cite{tnt2008}. 

Deviations of the quantities from chemical equilibrium with respect to weak reactions are triggered by the fluctuation of volume (or baryon number density $\rho_{\rm B}$) due to stellar oscillations, 
$\rho_{\rm B}^{\rm eq}\rightarrow \rho_{\rm B}(t)=\rho_{\rm B}^{\rm eq}+\delta \rho_{\rm B}(t)$, followed by the shift of  
physical quantities from the equilibrium values.
 In general, a shift of number density for particle species, $\delta\rho_{i} (t)$, from the chemical-equilibrium value $\rho_i^{\rm eq}$ is separated into two parts: 
\begin{equation}
\delta\rho_i(t) =\delta_{\rm v}\rho_i(t) + \delta_{\rm c}\rho_i(t)  \ , 
\label{eq:drhoi}
\end{equation}
where $\delta_{\rm v}\rho_i(t)$ denotes a shift due to  (i) the volume change $\delta V$ while the number $N_i$ of particles of species $i$ being fixed, i.e., being brought about by vibration of the volume with frozen weak reactions. 
It is simply written as
\begin{equation}
\delta_{\rm v}\rho_i(t) =Y_i^{\rm eq} \delta\rho_{\rm B} (t) 
\label{eq:dvrhoi}
\end{equation}
with particle fractions $Y_i^{\rm eq}$ in the equilibrium.~\footnote{In the following, the superscript $``{\rm eq}''$ is omitted.} 
The second term on the right hand side of Eq.~(\ref{eq:drhoi}), $\delta_{\rm c}\rho_i(t)$, denotes a shift due to 
(ii) the deviation of chemical equilibrium for weak reactions with the volume $V$ fixed. 
The time dependence of $\delta_{\rm c}\rho_i (t) $ is governed by rate equations with respect to the relevant weak reactions in the presence of KC.

 \section{Adiabatic sound velocity and $g$-modes in low temperature case}
 \label{sec:lowT}
 
 \subsection{Adiabatic sound velocity}
 \label{subsec:adiatic}
 
 In the low-temperature case, the relevant reaction rates are small and the shift of the number density of particle species due to (i) dominates over the one due to (ii),  i.e.,~$\delta_{\rm v}\rho_i \gg \delta_{\rm c}\rho_i$. 
In this case, 
 the deviations of the pressure, $\delta p$, and the energy density, $\delta \varepsilon$, are caused by 
 the effect (i) and written as 
\begin{equation}
\delta_{\rm v} p = \sum_i\rho_i \delta_{\rm v} \mu_i = \left(\sum_i \rho_i \hat\mu_i \right) \delta\rho_{\rm B}(t) \ \ , \ \ \ 
\delta_{\rm v}\varepsilon = \sum_i \mu_i\delta_{\rm v} \rho_i = \left(\sum_i \mu_i Y_i \right) \delta\rho_{\rm B}(t) \ , 
\label{eq:dep}
\end{equation}
where $\hat \mu_i\equiv (\partial\mu_i/\partial\rho_{\rm B})_{s,Y_j} $ with the chemical potential $\mu_i$ 
(for $i$=KC, baryons, leptons). The coefficients $\hat \mu_i$ are obtained adiabatically with the constant entropy per particle and $Y_j$ by the use of the EOS with the ($Y$+$K$) phase~\cite{m2025}. The details of derivation of $\hat\mu_i$ are referred to Ref.~\cite{smt2026}. 
From Eq.~(\ref{eq:dep}), the adiabatic sound velocity  $c_{\rm s}$ in the unit of the speed of light $c$ is expressed as
\begin{equation}
c_{\rm s}=\left(\delta_{\rm v} p/\delta_{\rm v} \varepsilon\right)^{1/2} = \left(\frac{\sum_i \rho_i \hat\mu_i}{\sum_i \mu_i Y_i} \right)^{1/2}  \ . 
\label{eq:vs}
\end{equation}

\subsection{Results on the sound velocity}
 \label{subsec:results}
 
\begin{figure}[h]
\begin{minipage}[l]{0.45\textwidth}
\begin{center}~\vspace{2.0cm}~
\includegraphics[height=0.30\textheight]{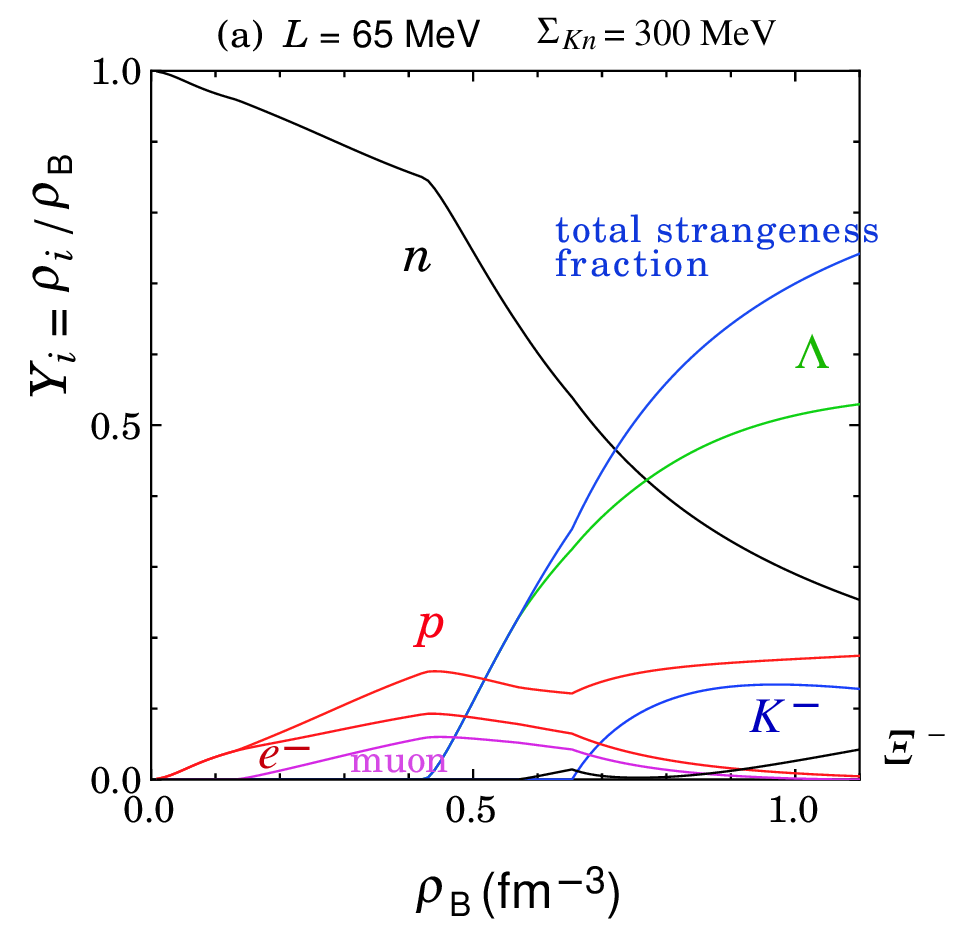}
\vspace{-1.0cm}~
\caption{The particle fractions as functions of baryon number density $\rho_{\rm B}$ for $\Sigma_{Kn}$ = 300~MeV and the slope $L$=65~MeV~\cite{m2025}.
}
\label{fig1}
\end{center}
\end{minipage}
\begin{minipage}[r]{0.55\textwidth}
The kink structures of $c_{\rm eq}$ stem from the density dependence of $dY_i/d\rho_{\rm B}$ in the second term of $\delta \rho_i$ in Eq.~(\ref{eq:delrhoi});  The $Y_{K^-}$ and $Y_\Lambda$ rise up rapidly across the onset densities, so that $c_{\rm eq}$ [=$\sum_i (\partial  p/\partial\rho_i)(\delta\rho_i/\delta\epsilon)$] exhibits a sharp change with density through $\delta\rho_i/\delta\epsilon$.
The decrease of $c_{\rm eq}$ across the onset density is more marked for the case of KC. On the other hand, $c_{\rm s}$ (the red lines) increase smoothly with density, which reflects the time lag of restoring the matter composition from the deviation due to oscillations.  
Indeed, the shift of number densities of  $\delta_{\rm v} \rho_i$ is written as $\delta_{\rm v}\rho_i=Y_i^{\rm eq} \delta\rho_{\rm B}$, revealing merely a moderate change as far as the transition proceeds continuously. \\
In Fig.~\ref{fig3}, we show the difference between the velocities squared, $(c_{\rm s})^2$$-$ $(c_{\rm eq})^2 $, as functions of $\rho_{\rm B}$,  
for which the gravity ($g$) mode oscillations related to Brunt-V\"ais\"al\"a frequencies [$\propto (c_{\rm s}^2 - c_{\rm eq}^2)/c_{\rm s}^2 c_{\rm eq}^2$] can be excited~\cite{ghosh2023}. 
In addition to a rapid rise at the onset of the $\Lambda$ hyperons, one can also see more remarkable rise at the onset of KC and subsequent rapid decrease for both cases of $\Sigma_{Kn}$ = 300~MeV and 400~MeV, which may serve as a signature unique to the ($Y$+$K$) phase.
\end{minipage}
\end{figure}

As one of the characteristic features for the ($Y$+$K$) phase, 
 the particle fractions are shown as functions of the baryon number density $\rho_{\rm B}$ in Fig.~\ref{fig1} for $\Sigma_{Kn}$ = 300~MeV.   
 The slope $L$, the derivative of the symmetry energy with respect to $\rho_{\rm B}$ at  saturation density $\rho_0$ (=0.16~fm$^{-3}$), is set to be 65~MeV~\cite{m2025}. 
 In both cases of $\Sigma_{Kn}$, onset of the $\Lambda$ hyperons occurs at $\rho_{\rm B}^c(\Lambda)$ =0.425~fm$^{-3}$ (=2.7$\rho_0$). For $\Sigma_{Kn}$=300~MeV, the $\Xi^-$ hyperons appear at a higher density and KC sets in at $\rho_{\rm B}^c(K^-)$=0.65~fm$^{-3}$ (=4.1$\rho_0$). 
For $\Sigma_{Kn}$ = 400~MeV, KC sets in at $\rho_{\rm B}^c(K^-)$=0.50~fm$^{-3}$ (3.1 $\rho_0$), preceding the onset of the $\Xi^-$ hyperons. Once KC appears, the $\Xi^-$-mixing is diminished or expelled to higher densities as a result of competing effects stemming from the repulsive $K$-$\Xi^-$ vector interaction.
It is to be noted that the $\Sigma^-$ hyperons do not appear over the relevant densities, since the $\Sigma^-$ potential depth is taken to be strongly repulsive~\cite{mmt2021,m2025}.

\begin{figure}[h]
\begin{minipage}[l]{0.50\textwidth}
\begin{center}~\hspace{-2.0cm}~
\includegraphics[height=0.60\textheight]{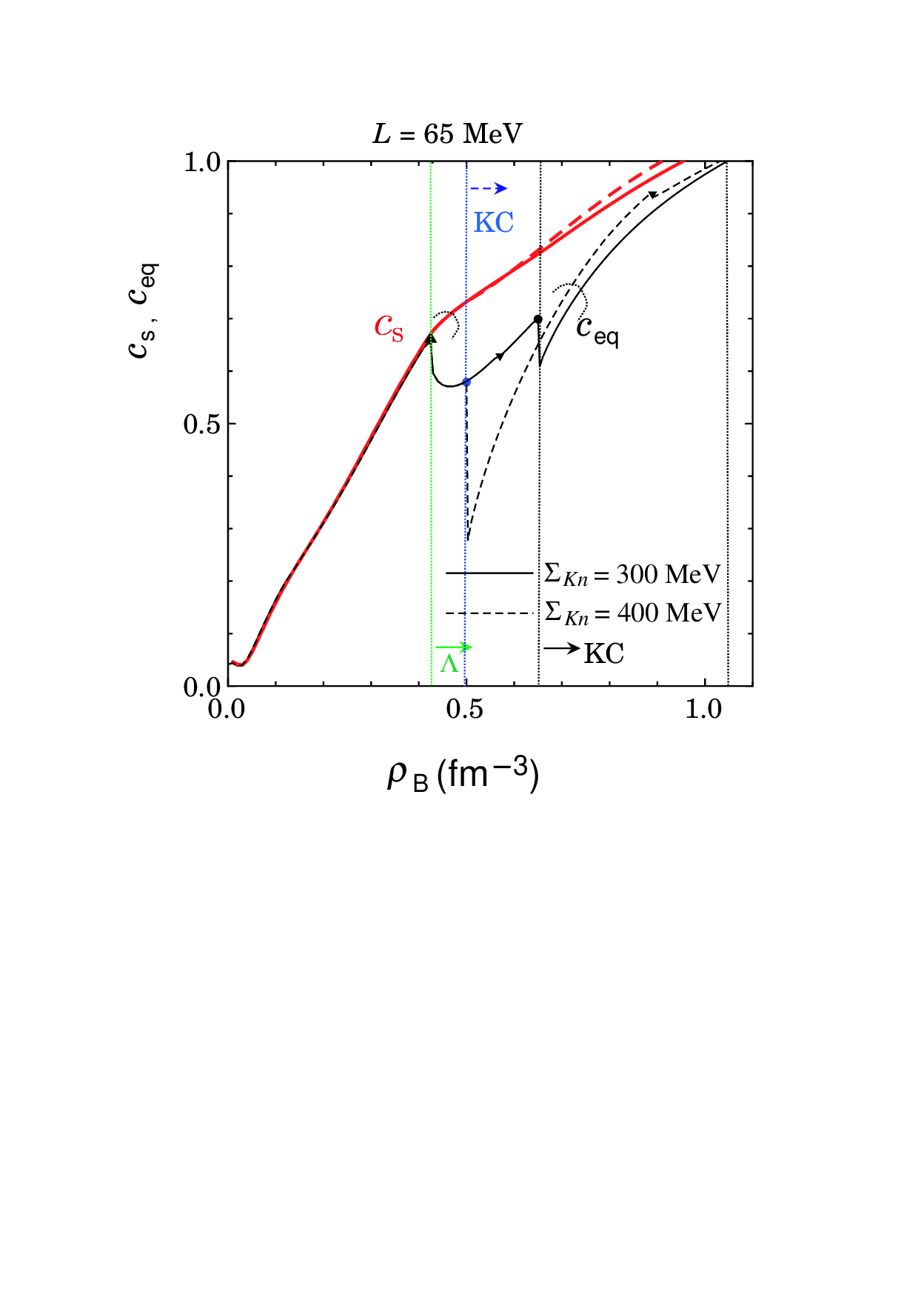}
~\vspace{-5.0cm}~
\caption{The adiabatic sound velocity $c_{\rm s}$ due to the frozen weak reactions as function of $\rho_{\rm B}$ for $L$ = 65~MeV (the red lines). For comparison, the conventional sound velocity $c_{\rm eq}\equiv\left(dp/d\epsilon\right)^{1/2}$ is also shown (the black lines) . See the text for details. 
}
\label{fig2}
\end{center}
\end{minipage}~
\begin{minipage}[r]{0.50\textwidth}
\begin{center}~
\includegraphics[height=0.60\textheight]{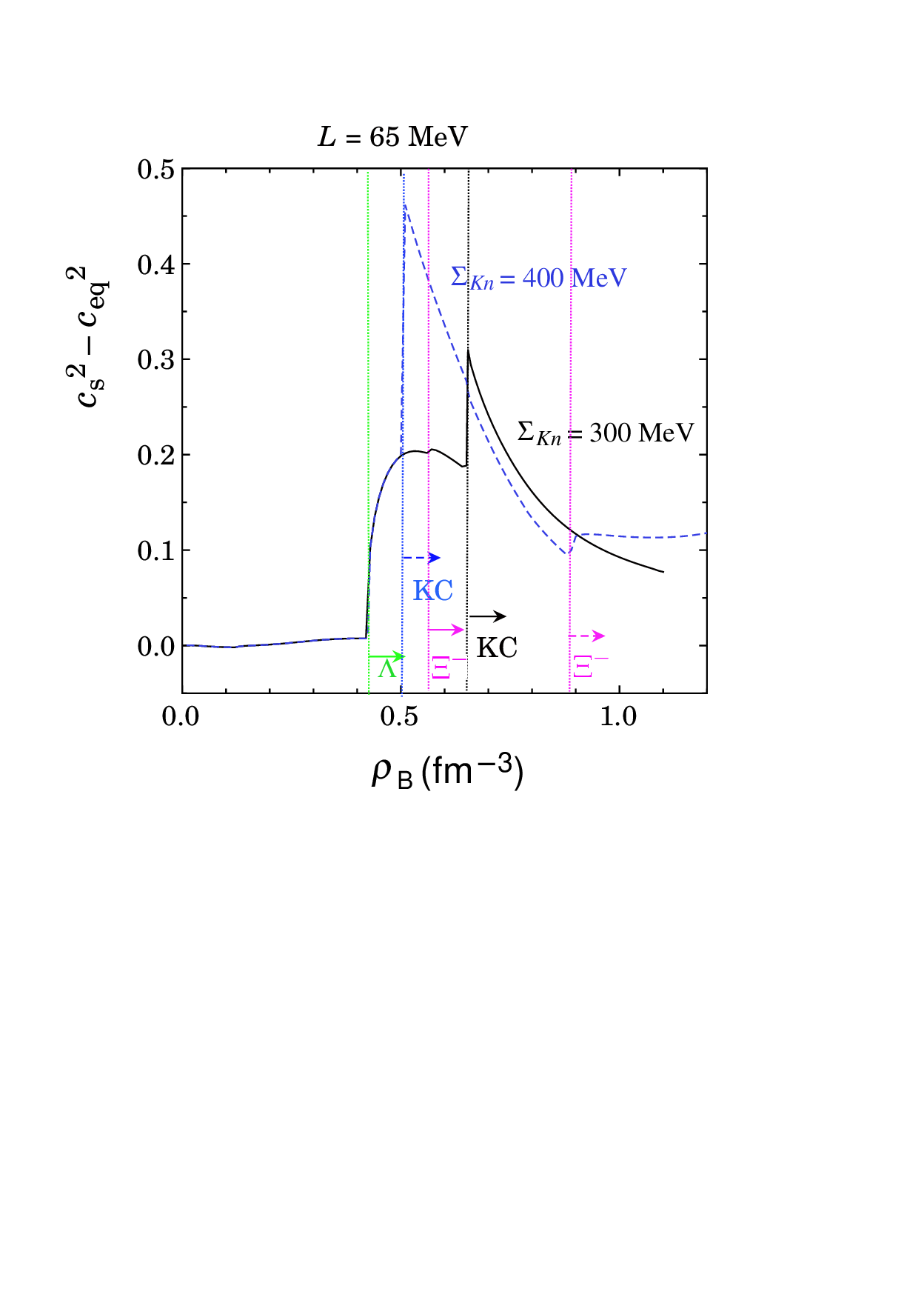}
~\vspace{-5.0cm}~
\caption{The difference between the velocities squared, $(c_{\rm s})^2$$-$ $(c_{\rm eq})^2$, as functions of $\rho_{\rm B}$ for $L$ = 65~MeV. The green vertical line denotes the onset density of the $\Lambda$ hyperons. Two magenta lines denote the onset densities of the $\Xi^-$ hyperons for $\Sigma_{Kn}$ = 300 MeV and 400 MeV. See the text for details. 
}
\label{fig3}
\end{center}
\end{minipage}
\end{figure}

In Fig.~\ref{fig2}, we show the results for $c_{\rm s}$ in the unit of the speed of light as functions of $\rho_{\rm B}$ by the red lines in the case of $L$ = 65~MeV. The solid line (dashed line) is for $\Sigma_{Kn}$ = 300~MeV (400~MeV). For comparison, the conventional sound velocity, $c_{\rm eq}\equiv (dp/d\epsilon)^{1/2}$, is also shown in the black lines. One can see kink structures for the latter ($c_{\rm eq}$) at the onset densities of both the $\Lambda$, $\Xi^-$ hyperons and KC. 
In this case, change in number densities of particle species $i$ due to change in $\rho_{\rm B}$ is written as
\begin{equation}
\delta \rho_i=\delta (Y_i \ \rho_{\rm B})=Y_i \delta\rho_{\rm B}+\rho_{\rm B}(dY_i/d\rho_{\rm B}) \delta\rho_{\rm B} \ .
\label{eq:delrhoi}
\end{equation}~

\section{Time evolution of $\delta_{\rm c} \rho_i$  in high temperature case}
\label{sec:rate-eq}
 
\subsection{Rate equation for the Kaon-induced Urca (KU) process}
\label{subsec:N-KU}

Next we consider high $T$ case, where both effects (i) and (ii) are responsible to dynamical evolution of dense matter in neutron stars. In particular, the latter effect leads to dissipation of vibrational energy for relevant oscillation modes.
Here, for simplicity, we only take into account the Kaon-induced Urca process associated with nucleons [abbreviated to (N-KU); $N=p, n$], which brings about the rapid cooling through neutrino emissions unique to KC~\cite{tatsumi1988}. We also take into account only electrons for leptons, neglecting muons.

The KU process is given by 
\begin{subequations}~\label{eq:N-KU}
\begin{eqnarray}
N+\langle K^-\rangle &\rightarrow& N+e^- +\bar \nu_e  \ , \label{eq:N-KU1} \\
N+e^- &\rightarrow& N+\langle K^-\rangle +\nu_e  \ , \label{eq:N-KU2} 
\end{eqnarray}
\end{subequations}
where the $\langle K^-\rangle$ stands for the classical kaon field. 
From Eq.~(\ref{eq:N-KU}) one can see the relations between $\delta_{\rm c}\rho_i (t)$, 
\begin{eqnarray}
\delta_{\rm c}^{\rm (N-KU)} \rho_e (t)& = & - \ \delta_{\rm c}^{\rm (N-KU)} \rho_{K^-}(t) \ , \\ \cr
\delta_{\rm c}^{\rm (N-KU)} \rho_b (t)& = & 0 \qquad ({\rm for } \ b = p, n, \Lambda, \Xi^-) \ .
\label{eq:dcrelation}
\end{eqnarray}

The rate equation for the (N-KU) process is given by
\begin{equation}
\frac{d}{dt}\delta_c^{\rm (N-KU)}\rho_e(t)=\Gamma^{\rm (N-KU)}\left(\xi^{\rm (N-KU)}(t)\right)-\Gamma^{\rm (N-KU)}\left(-\xi^{\rm (N-KU)}(t)\right) \ , 
\label{eq:rate-N-KU}
\end{equation}
where $\Gamma^{\rm (N-KU)}\left(u\right)$ is the reaction rate for the forward (N-KU) process (\ref{eq:N-KU1}) with
\begin{equation}
\xi^{\rm (N-KU)} (t)\equiv (\mu_e (t) - \mu_{K}(t))/T \ ,
\label{eq:xi-N-KU}
\end{equation}
which is the measure of deviation from the chemical equilibrium for the (N-KU) process scaled by the temperature $T$. 
The reaction rate in Eq.~(\ref{eq:rate-N-KU}) is given as
\begin{equation}
\Gamma^{\rm (N-KU)}(u) =\widetilde R T^5 I_2(u) \ , 
\label{eq:rr-fN-KU}
\end{equation}
where 
\begin{equation}
\widetilde R\equiv \frac{G_{\rm F}^2}{32\pi^5}{\widetilde M}_N^{\ast 2}\mu_e^{\rm eq} \ \overline{H^{\mu\nu} L_{\mu\nu}}_N 
\label{eq:Rtil}
\end{equation}
and 
\begin{equation}
I_n(u)\equiv \int_0^\infty dx x^n\frac{\pi^2+(x+u)^2}{1+e^{x+u}} \ .
\label{eq:In}
\end{equation}
In Eq.~(\ref{eq:Rtil}), $G_{\rm F}$ is the Fermi coupling constant, ${\widetilde M}_N^\ast$ the effective nucleon mass: ${\widetilde M}_N^\ast=M_N-g_{\sigma N}\langle \sigma\rangle- \Sigma_{Kn}(1-\cos\theta)$ with $g_{\sigma N}$ being the $\sigma$-meson-$N$ coupling constant, $\langle\sigma\rangle$ the $\sigma$-mean field  in the RMF, and 
$\overline{H^{\mu\nu} L_{\mu\nu}}_N$ is the reduced squared matrix element for (\ref{eq:N-KU1}).
The r.h.s. of Eq.~(\ref{eq:xi-N-KU}) can be written in terms of the shifts of the number densities of the relevant species: 
One obtains
\begin{equation}
\xi^{\rm (N-KU)} (t) = \frac{1}{T}\left(\tilde\mu \delta\rho_{\rm B}(t) +\kappa \delta_{\rm c}^{\rm (N-KU)} \rho_e(t)\right)  \ ,
\label{eq:xi3}
\end{equation}
where one has written 
$\displaystyle 
\delta_{\rm v} \mu_e (t) - \delta_{\rm v} \mu_K(t)=
\tilde\mu \delta\rho_{\rm B}(t)$
and $\displaystyle 
\delta_{\rm c}^{\rm (N-KU)} \mu_e(t) - \delta_{\rm c}^{\rm (N-KU)} \mu_K(t) = \kappa\delta_{\rm c}^{(N-KU)}\rho_e(t)$
by the use of relations, $\delta_{\rm c}^{(N-KU)} \rho_{K^-} (t) = - \delta_{\rm c}^{(N-KU)} \rho_e(t)$, $\delta_{\rm c}^{(N-KU)} \rho_b(t)$ = 0 ($b=p, n, \Lambda, \Sigma^-,\Xi^-$). 
The coefficients $\tilde\mu$, $\kappa$ in Eq.~(\ref{eq:xi3}) and other quantities $\delta_{\rm v}\hat{\cal O}$, $\delta_{\rm c}\hat{\cal O}$ are obtained from the underlying EOS with the ($Y$+$K$) phase~\cite{smt2026}.

On the assumption that $|\xi^{\rm (N-KU)}(t)| < 1$, the reaction rate on the r.h.s. of Eq.~(\ref{eq:rate-N-KU}) is expanded by $\xi^{\rm (N-KU)}(t)$ as 
\begin{equation}
\frac{d}{dt}\delta_c^{\rm (N-KU)}\rho_e(t)=2I_2'(0)\widetilde R T^5 \xi^{\rm (N-KU)}(t) +O(\xi^3)
\label{eq:approx-N-KU}
\end{equation}
with $I_2'(0)\equiv d I_2(u)/du|_{u=0}=-7\pi^4/60$.

\subsection{Interference in time evolution of $\delta\rho_e(t)$}
\label{subsec:t-rhoe}

In the subsequent discussion, a radial harmonic oscillation is assumed for the volume fluctuation:
\begin{equation}
\delta\rho_{\rm B}(t)=\delta\rho_{\rm B}\sin\omega t
\label{eq:radial}
\end{equation}
with $\omega$ (=2$\pi/\tau$) being the angular frequency and $\tau$ being the period of oscillation.
Differentiating Eq.~(\ref{eq:xi3}) with respect to time, and substituting Eq.~(\ref{eq:approx-N-KU}), 
\begin{equation}
\frac{d}{dt}\xi^{\rm (N-KU)}(t) = \omega \frac{\tilde\mu}{T} \delta\rho_{\rm B} \cos\omega t 
- \omega g \xi^{\rm (N-KU)}(t) + O(\xi^3)  \ , 
\label{eq:dtdxi}
\end{equation}
where 
\begin{equation}
g\equiv 2\frac{\kappa}{\omega}|I_2'(0)| \widetilde R T^4 \ .
\label{eq:g}
\end{equation}

With the initial condition $\xi^{(N-KU)}(0) = 0$, a solution to Eq.~(\ref{eq:dtdxi}) is given by
\begin{equation}
\xi^{\rm (N-KU)}(t) =\frac{\tilde\mu}{T} \delta\rho_{\rm B} \frac{1}{1+g^2}\Big\lbrack \sin\omega t+g\left(\cos\omega t-e^{-\omega g t} \right) \Big\rbrack \ . 
\label{eq:sol-xi-highT}
\end{equation}

From Eqs.~(\ref{eq:approx-N-KU}) and (\ref{eq:sol-xi-highT}), one obtains
\begin{eqnarray}
\delta_c^{\rm (N-KU)}\rho_e(t) &=& \frac{\tilde \mu}{\kappa} \delta\rho_{\rm B} \frac{g}{1+g^2}
\Bigg\lbrack \cos\omega t-g\left(\sin\omega t+\frac{1}{g}e^{-\omega g t} \right) \Bigg\rbrack \cr
&\rightarrow&\frac{\tilde \mu}{\kappa} \delta\rho_{\rm B} \sin\phi \cos(\omega t+\phi) \ , 
\label{eq:sol-dcrhoe}
\end{eqnarray}
where $\phi$ satisfies $\tan\phi=g$. It is to be noted that the $\phi$ depends on $T$ through $g$.
Finally one obtains
\begin{equation}
\delta \rho_e(t)=\delta_{\rm v}\rho_e(t) + \delta_{\rm c}^{\rm (N-KU)} \rho_e(t) 
=\Bigg\lbrace Y_e\sin\omega t+\frac{\tilde\mu}{\kappa}\sin\phi\cos(\omega t+\phi) \Bigg\rbrace
\delta \rho_{\rm B} \ .
\label{eq:drhoe-highT}
\end{equation}
One can see from Eq.~(\ref{eq:drhoe-highT}) that 
there is a phase shift by $\phi+\pi/2$ in the waveform of $\delta_{\rm c}^{\rm (N-KU)} \rho_e(t)$ from the original waveform of $\delta \rho_{\rm B}(t) \  (=\delta \rho_{\rm B}\sin\omega t)$ . 
For a high $T$ case, the value of $g$, which depends on $T^4$ [Eq.~(\ref{eq:g})], becomes large, so that the exponential factor ($\propto \exp(-\omega g t)$) damps rapidly. 
One can classify the low $T$ and high $T$ cases as $g\ll 1$ and $g\gtrsim 1$, respectively~\cite{smt2026}.

\begin{figure}[H]
\begin{minipage}[l]{0.50\textwidth}
\begin{center}
\includegraphics[height=0.55\textheight]{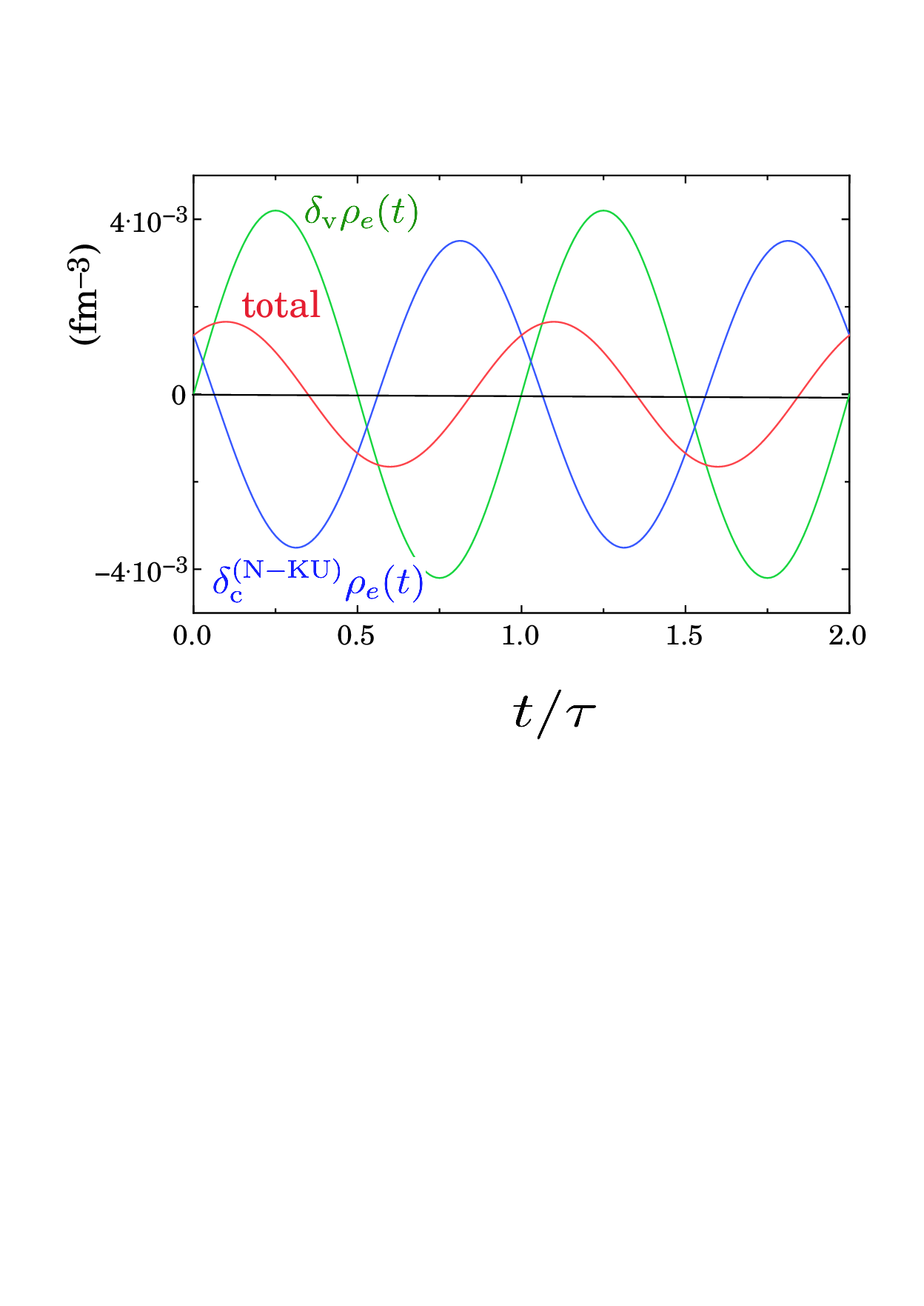}~
\vspace{-5.0cm}~
\caption{Time dependence of $\delta_{\rm v} \rho_e (t)$, $\delta_{\rm c} \rho_e (t)$, and the total deviation of the electron number density, $\delta \rho_e (t)$ in case of $T= 5\times 10^{10}$~K,  $\tau=10^{-3}$~sec, $\delta\rho_{\rm B}/\rho_{\rm B}$=0.1, and $\rho_{\rm B} \sim 4.1~\rho_0$, for $\Sigma_{Kn}$ = 300~MeV and the slope $L$=65~MeV~\cite{m2025}.
}
\label{fig4}
\end{center}
\end{minipage}
\begin{minipage}[r]{0.50\textwidth}
 \section{Summary and concluding remarks}

We have studied the dynamical response of the ($Y$+$K$) phase to neutron-star oscillations. In the low temperature case, $T\lesssim 10^{10}$~K, the deviation in the quantities (chemical potential $\mu_i$, pressure $p$, energy density $\epsilon$,$\cdots$) are described in terms of $\delta_{\rm v}\rho_i$ with relevant weak reactions being frozen.
The adiabatic sound velocity $c_{\rm s}$ out of equilibrium induced by $\delta \rho_{\rm B}(t)$  increases monotonically
with $ \rho_{\rm B}$, while the standard sound velocity in chemical equilibrium, $c_{\rm eq}$, has kink structures at the onset of hyperons and KC. Further, the difference of these squared velocities, $c_{\rm s}^2-c_{\rm eq}^2$, which is related with the g-mode oscillation frequency (the Brunt-V\"ais\"al\"a frequency)~\cite{smt2026}, shows a bump and a kink structure at the onset of the $\Lambda$ hyperons and KC, respectively. The eigen-frequencies of the g-mode and other oscillation modes are to be obtained in the same framework~\cite{smt2026}.
\end{minipage}
\end{figure}

As an example, we consider the high-temperature case of $T=5\times 10^{10}$~K. The parameters are set to $\tau=10^{-3}$~sec, $\delta\rho_{\rm B}/\rho_{\rm B}$=0.1. For $\rho_{\rm B} \sim 4.1~\rho_0$, $Y_e$ = 0.065, and one obtains $\tilde \mu\sim$ 47~MeV$\cdot$fm$^3$, $\kappa\sim$~40~fm$^2$, and $g$ = 2.4.
In Fig.~\ref{fig4}, the time dependence of $\delta_{\rm v} \rho_e (t)$, $\delta_{\rm c} \rho_e (t)$, and total deviation of the number density, $\delta \rho_e (t)$ (=$\delta_{\rm v}\rho_e (t)+\delta_{\rm c}\rho_e (t)$), are shown. In the case of high $T= 5\times 10^{10}$~K, an interference between  $\delta_{\rm v} \rho_e(t)$ and $\delta_{\rm c} \rho_e(t)$ becomes remarkable. As a result, the amplitude and phase of the $\delta \rho_e(t)$ are modified from the low $T$ case, where only the $\delta_{\rm c}\rho_e(t)$ is negligible. In particular, dominance of the effect (ii) leads to dissipation of the vibrational energy of neutron stars~\cite{Finzi1968}.

For a high $T$ case, $T\gtrsim 5\times 10^{10}$~K, an interference between the effect (i) and (ii) for the shift of number densities becomes remarkable.  In particular, dominance of the effect (ii) leads to damping of oscillations and dissipation of the vibrational energy of neutron stars. 
We will investigate the combined effects of both (i) and (ii) and consider the response of the ($Y$+$K$) phase to the neutron-star oscillations and implications for gravitational wave frequencies in the future. 
Detailed application of the results  
with realistic methods based on asteroseismology is in progress~\cite{smt2026}.

\end{document}